\documentclass[aps,prd,reprint,nofootinbib,superscriptaddress]{revtex4-2}
\usepackage{amsmath,amssymb,bm}
\usepackage{graphicx}
\usepackage{tikz}
\usetikzlibrary{arrows.meta,decorations.markings,calc}
\usepackage[colorlinks=true,linkcolor=blue!50!black,citecolor=blue!50!black,urlcolor=blue!50!black]{hyperref}

\newcommand{\dd}{\mathrm{d}}
\newcommand{\vv}{\bm{v}}
\newcommand{\vB}{\bm{B}}
\newcommand{\vE}{\bm{E}}
\newcommand{\vmu}{\bm{\mu}}
\newcommand{\vs}{\bm{s}}
\newcommand{\vp}{\bm{p}}
\newcommand{\vJ}{\bm{J}}
\newcommand{\vS}{\bm{S}}
\newcommand{\vL}{\bm{L}}
\newcommand{\En}{\mathcal{E}}   

\begin{document}

\title{Hidden momentum and chirality suppression}

\author{M.~Jamil Aslam}
\affiliation{Department of Physics, Quaid-i-Azam University, Islamabad 45320, Pakistan}

\author{Andrzej Czarnecki}
\affiliation{Department of Physics, University of Alberta, Edmonton, Alberta T6G 2E1, Canada}

\begin{abstract}
  A magnetic dipole at rest in an electric field carries hidden
  mechanical momentum. We show how this momentum enters the torque on
  a neutral particle moving through a transverse magnetic field. The
  laboratory torque is that of a moment
  $\vmu_\perp+\vmu_\parallel/\gamma$, where $\gamma$ is the Lorentz
  factor, the components refer to the velocity, and $\vmu$ is the
  rest-frame moment. The Dirac equation with a Pauli term gives the
  same result; the factor $1/\gamma=m/E$ arises there
  from a chirality-flipping, helicity-preserving operator. Hidden
  momentum gives a classical explanation of this suppression. A 
  light Dirac neutrino provides an example: its magnetic moment is
  proportional to its mass, and the torque on a longitudinal moment
  vanishes quadratically with the mass at fixed energy.
\end{abstract}

\maketitle

\section{Introduction}
\label{sec:intro}

A current loop with magnetic moment $\vmu$, at rest in an electric
field $\vE$, carries the momentum ($\hbar=c=1$)
\begin{equation}
\vp_{\rm h}=\vmu\times\vE,
\label{eq:ph}
\end{equation}
while its center of energy rests. The charge
carriers gain energy where they move along $\vE$ and lose it on the
opposite side of the loop. Since their momentum depends on their
energy, the momenta of the two sides do not
cancel~\cite{Griffiths:2013}. This hidden mechanical momentum balances the  field momentum in
a static system, as
required by the theorem on the motion of the center of
energy~\cite{Coleman:1968zza,babson2009hidden}.

Shockley and James introduced hidden momentum to account for this
balance~\cite{Shockley67}. It also occurs for Dirac particles and in
the Aharonov--Casher effect~\cite{Shockley:1968,Aharonov:1984xb,Aharonov:1988zz}.
Its role in angular-momentum is illustrated by Mansuripur's
paradox~\cite{Mansuripur:2012}: a moving magnetic dipole can feel a
torque that is absent in its rest frame. The torque supplies the
changing orbital angular-momentum
$\bm r\times\vp_{\rm h}$~\cite{Griffiths:2013,McDonald:2012}.

Our aim is to connect hidden momentum with chirality suppression.
We consider a neutral particle moving through a transverse magnetic
field, with its rest-frame magnetic moment along the velocity.
The laboratory torque is $\mu B/\gamma$, although the rest-frame
field is enhanced by $\gamma$. How does this suppression arise,
and how is it described for an elementary fermion?

To answer these questions we derive the torque both classically
and from the Dirac equation with a Pauli term. The classical
calculation includes the angular-momentum carried by hidden
momentum. The Dirac calculation gives the same factor
$1/\gamma=m/E$ through a moment operator that flips chirality
while preserving helicity. Comparing the two calculations gives
a classical interpretation of this suppressed matrix element.
Earlier comparisons with the Dirac equation concerned slowly
moving particles~\cite{Aharonov:1984xb,Aharonov:1988zz}.
To our knowledge, the connection between hidden momentum and
this chirality suppression has not been identified before.

We illustrate the result with the magnetic moment of a light Dirac
neutrino, whose mass dependence makes the two sources of suppression
easy to separate.

The result also applies to muon $g-2$. Neutrino spin
precession has been proposed to modify the muon anomaly inferred
from the decay-positron time spectrum~\cite{Carneiro:2023avy},
with different shifts at Fermilab and
J-PARC~\cite{Carneiro:2026kuz}. We examine the neutrino
angular-momentum evolution used in this proposal and show how hidden
momentum removes its apparent Lorentz enhancement.

Section~\ref{sec:hidden} reviews hidden momentum and identifies
the angular-momentum components needed for a Lorentz transformation.
Section~\ref{sec:torque} uses them to derive the laboratory torque and distinguishes
the torque from the polarization-precession rate.
Section~\ref{sec:dirac} obtains the same torque from the
Dirac--Pauli equation. Section~\ref{sec:chirality} explains the role of chirality.
A Dirac-neutrino example separates the two sources of mass
suppression and illustrates the implications for the proposed
effect on muon $g-2$.

\section{Hidden momentum of a dipole}
\label{sec:hidden}

\subsection{Current loop}
\label{sec:loopmodel}

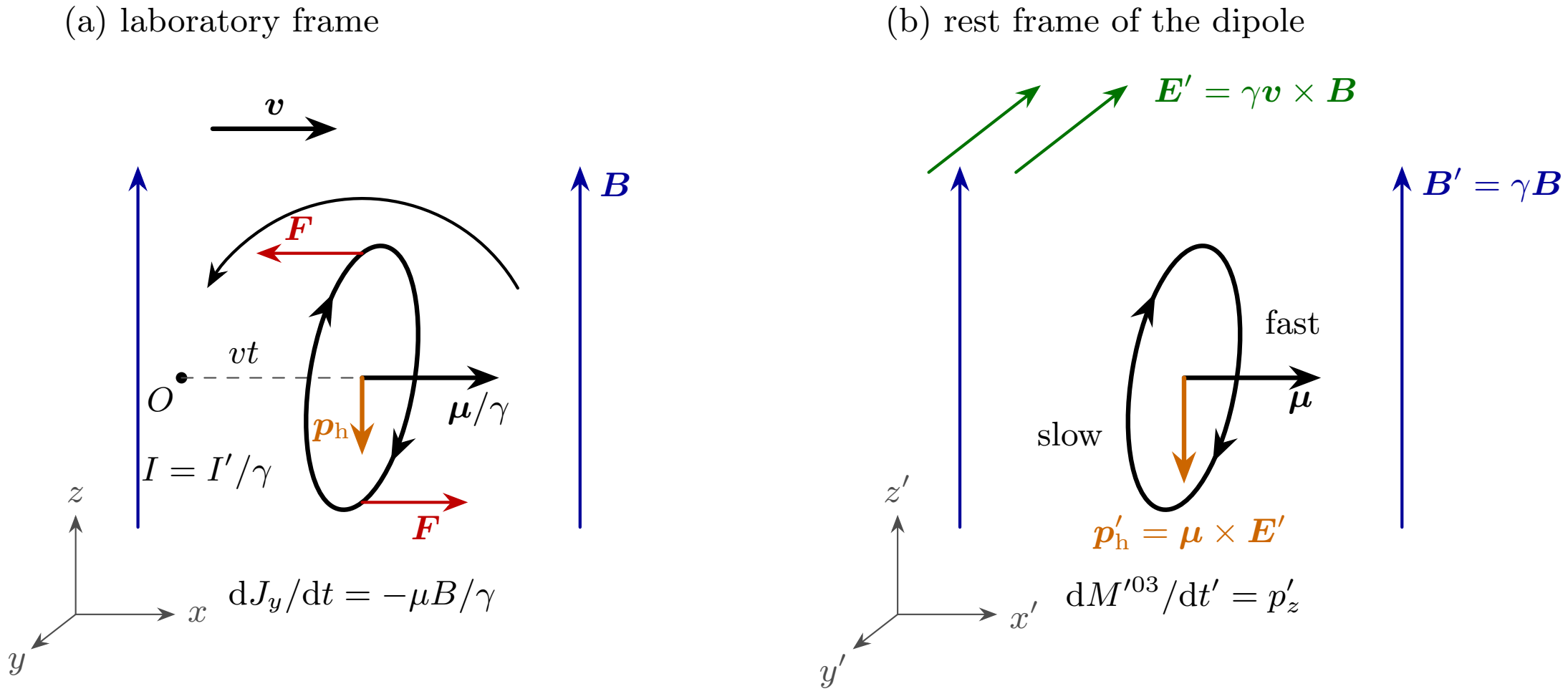
\begin{figure*}[htb]
\centering
\begin{tikzpicture}[scale=1.15,>=Stealth,line cap=round,line join=round,
  axis/.style={->,thin,gray!60!black},
  vec/.style={->,very thick},
  force/.style={->,thick,red!75!black},
  hid/.style={->,very thick,orange!80!black},
  field/.style={->,thick,blue!60!black},
  efield/.style={->,thick,green!45!black},
  lbl/.style={font=\small}]
\begin{scope}
  \node[lbl,anchor=west] at (-2.5,2.85) {(a) laboratory frame};
  \draw[axis] (-2.3,-1.9) -- (-1.5,-1.9) node[right,lbl] {$x$};
  \draw[axis] (-2.3,-1.9) -- (-2.3,-1.1) node[above,lbl] {$z$};
  \draw[axis] (-2.3,-1.9) -- (-2.66,-2.18) node[below left,lbl,inner sep=1pt] {$y$};
  \foreach \xx in {-1.8,1.75} {\draw[field] (\xx,-1.2) -- (\xx,1.7);}
  \node[field,lbl,anchor=west] at (1.8,1.55) {$\vB$};
  \fill (-1.45,0) circle (1.3pt);
  \node[lbl,anchor=north east,inner sep=1pt] at (-1.47,-0.04) {$O$};
  \draw[dashed,gray!60!black] (-1.45,0) -- (-0.03,0);
  \node[lbl,anchor=south] at (-0.95,0.02) {$vt$};
  \draw[very thick,postaction={decorate},
        decoration={markings,
          mark=at position 0.12 with {\arrowreversed{Stealth}},
          mark=at position 0.62 with {\arrowreversed{Stealth}}}]
     (0,0) ellipse [x radius=1.0718,y radius=0.4199,rotate=80.55];
  \node[lbl,anchor=east] at (-0.62,-0.75) {$I=I'/\gamma$};
  \draw[vec] (0,0) -- (1.1,0) node[below,lbl,pos=0.85] {$\vmu/\gamma$};
  \draw[vec] (-1.2,2.0) -- (-0.2,2.0) node[above,lbl,pos=0.5] {$\vv$};
  \draw[hid] (0,0) -- (0,-0.62);
  \node[lbl,anchor=east,orange!80!black,inner sep=1pt] at (-0.05,-0.42) {$\vp_{\rm h}$};
  \draw[force] (0,1) -- (-0.85,1) node[above,lbl,pos=0.6] {$\bm F$};
  \draw[force] (0,-1) -- (0.85,-1) node[below,lbl,pos=0.6] {$\bm F$};
  \draw[->,thick] (1.25,0.72) arc[start angle=30,end angle=150,radius=1.44];
  \node[lbl] at (0,-1.75) {$\dd J_y/\dd t=-\mu B/\gamma$};
\end{scope}
\begin{scope}[xshift=6.6cm]
  \node[lbl,anchor=west] at (-2.5,2.85) {(b) rest frame of the dipole};
  \draw[axis] (-2.3,-1.9) -- (-1.5,-1.9) node[right,lbl] {$x'$};
  \draw[axis] (-2.3,-1.9) -- (-2.3,-1.1) node[above,lbl] {$z'$};
  \draw[axis] (-2.3,-1.9) -- (-2.66,-2.18) node[below left,lbl,inner sep=1pt] {$y'$};
  \foreach \xx in {-1.8,1.75} {\draw[field] (\xx,-1.2) -- (\xx,1.7);}
  \node[field,lbl,anchor=west] at (1.8,1.55) {$\vB'=\gamma\vB$};
  \foreach \s in {-1.6,-0.9} {\draw[efield] ($(\s,2.0)+(-0.45,-0.35)$) -- ($(\s,2.0)+(0.45,0.35)$);}
  \node[efield,lbl,anchor=west] at (-0.35,2.3) {$\vE'=\gamma\vv\times\vB$};
  \draw[very thick,postaction={decorate},
        decoration={markings,
          mark=at position 0.12 with {\arrowreversed{Stealth}},
          mark=at position 0.62 with {\arrowreversed{Stealth}}}]
     (0,0) ellipse [x radius=1.0718,y radius=0.4199,rotate=80.55];
  \node[lbl,anchor=west] at (0.55,0.45) {fast};
  \node[lbl,anchor=east] at (-0.55,-0.45) {slow};
  \draw[vec] (0,0) -- (1.1,0) node[below,lbl,pos=0.85] {$\vmu$};
  \draw[hid] (0,0) -- (0,-0.85);
  \node[lbl,anchor=north,orange!80!black] at (0.05,-1.0) {$\vp'_{\rm h}=\vmu\times\vE'$};
  \node[lbl] at (0,-1.75) {$\dd M'^{03}/\dd t'=p'_z$};
\end{scope}
\end{tikzpicture}
\caption{A current loop with its magnetic moment along the velocity
and the external field transverse to it.
(a)~In the laboratory, time dilation reduces the current to
$I'/\gamma$ and the moment to $\mu/\gamma$. The forces $\bm F$
produce the torque $\mu B/\gamma$. The hidden momentum also carries
orbital angular-momentum about $O$.
(b)~In the rest frame, the motional electric field makes the carriers
faster on one side of the loop. The resulting hidden momentum
$\vp'_{\rm h}=\vmu\times\vE'$ gives
$\dd M'^{03}/\dd t'=p'_z$, which must be included in the boost to
the laboratory.}
\label{fig:loop}
\end{figure*}

A rectangular loop with sides $a$ and $b$ and current $I$ has $\mu=Iab$. Let it rest in a uniform electric field parallel
to the $a$ sides. A carrier of charge $q$, energy
$\varepsilon$, and speed $u$ has momentum $\varepsilon u$. There
are $I/(qu)$ carriers per unit length, so each side of length $b$
carries momentum $(I/q)\varepsilon b$ along its current. The currents
in these two sides are opposite, and the carrier energies differ by
the work $qEa$ done along a side of length $a$. Their net momentum is
\begin{equation}
p_{\rm h}=\frac{I}{q}\,qEa\,b=\mu E ,
\label{eq:rect}
\end{equation}
along $\vmu\times\vE$~\cite{Griffiths:2013}. Using the
nonrelativistic carrier momentum $m_qu$ would instead give zero.
Figure~\ref{fig:loop}(b) shows the corresponding fast and slow sides
of a circular loop.

\subsection{Energy flow and the center of energy}
\label{sec:coe}

Energy flow gives the same result without invoking the
carriers. Let $T^{\mu\nu}$ be the symmetric energy-momentum tensor
of the dipole's matter. The current density $\bm j$ receives energy
from the external field at the rate
$\bm j\cdot\vE$ per unit volume,
\begin{equation}
\partial_tT^{00}+\partial_kT^{0k}=\bm j\cdot\vE .
\label{eq:power}
\end{equation}
Multiplying by $x^i$ and integrating over the dipole gives
\begin{equation}
\frac{\dd}{\dd t}\int x^iT^{00}\,\dd^3x=P^i+\int x^i\,\bm j\cdot\vE\,\dd^3x ,
\label{eq:coe}
\end{equation}
where $P^i=\int T^{0i}\dd^3x$ is the momentum of the matter. For a
dipole at rest with stationary internal motion, the left side
vanishes. A localized stationary current satisfies
$\int x^ij^k\,\dd^3x=\epsilon^{ikl}\mu_l$, so in a uniform field
\begin{equation}
\bm P=-\int\bm x\,(\bm j\cdot\vE)\,\dd^3x=\vmu\times\vE ,
\label{eq:Pcoe}
\end{equation}
independently of the carriers~\cite{Aharonov:1988zz,mcdonald2012defHM}.
The field supplies energy to one part of the dipole and removes it
from another. This steady internal flow carries the
momentum~\eqref{eq:Pcoe}~\cite{Shockley67}. For a closed system, the
source term in Eq.~\eqref{eq:coe} would be absent, giving uniform
motion of the center of energy~\cite{Coleman:1968zza}.

In covariant form, Eq.~\eqref{eq:coe} concerns the time-space
components of the angular-momentum tensor of the dipole,
\begin{equation}
M^{0i}=tP^i-\int x^iT^{00}\,\dd^3x .
\label{eq:M0i}
\end{equation}
These components generate boosts~\cite{Coleman:1968zza}. They are
constant for an isolated body. For a dipole at rest in an electric
field they grow linearly in time, while its center of energy stays
fixed:
\begin{equation}
\frac{\dd M^{0i}}{\dd t}=P^i=(\vmu\times\vE)^i .
\label{eq:dM0i}
\end{equation}
McDonald used the corresponding torque-tensor components to resolve
Mansuripur's paradox by a Lorentz
transformation~\cite{McDonald:2012}. We use the same approach in
Sec.~\ref{sec:torque}.

\subsection{Canonical and kinetic momentum}
\label{sec:canonical}

For a point dipole, hidden momentum appears in the Lagrangian.
Keeping the interaction through first order in $\vv$
gives~\cite{Aharonov:1984xb,Anandan:1999ig}
\begin{equation}
L=\tfrac12m\vv^2+\vmu\cdot\vB+\vv\cdot(\vmu\times\vE) .
\label{eq:lagr}
\end{equation}
The last term is the interaction of the moment with the magnetic field
$-\vv\times\vE$ of its rest frame. The canonical momentum is
\begin{equation}
\vp=m\vv+\vmu\times\vE ,
\label{eq:pcan}
\end{equation}
so the canonical momentum of a dipole at rest is its hidden
momentum~\cite{Anandan:1997ww,Anandan:1998eg,Anandan:1999ig}. The term linear in
$\vv$ also gives the Aharonov--Casher phase. Aharonov and Casher
derived this interaction from the Dirac equation with a Pauli
term~\cite{Aharonov:1984xb}, establishing the connection to an
elementary fermion.

\section{Torque on a moving dipole}
\label{sec:torque}

\subsection{Rest frame}
\label{sec:rest}

Consider a neutral particle of mass $m$ and magnetic moment $\vmu$
moving with velocity $\vv=v\hat{\bm x}$ through a uniform magnetic
field $\vB=B\hat{\bm z}$, with Lorentz factor $\gamma=1/\sqrt{1-v^2}$.
We work to first order in the external field. Take the rest-frame
moment to be longitudinal at the instant considered,
$\vmu=\mu\hat{\bm x}$. The torque points along $-\hat{\bm y}$, so
we follow the $y$ component of the total angular-momentum
$\vJ=\vL+\vS$ about the point that the particle passes at $t=0$.

In the rest frame of the particle (primed quantities, time $t'$), the
fields are
\begin{equation}
\vB'=\gamma\vB, \qquad
\vE'=\gamma\,\vv\times\vB=-\gamma vB\,\hat{\bm y} .
\label{eq:fields}
\end{equation}
The spin $\vs'$ feels the torque $\vmu\times\vB'$,
\begin{equation}
\frac{\dd s'_y}{\dd t'}=-\gamma\mu B .
\label{eq:spinrest}
\end{equation}
The particle also carries the hidden momentum
\begin{equation}
\vp'_{\rm h}=\vmu\times\vE', \qquad p'_z=-\gamma v\mu B ,
\label{eq:hidden}
\end{equation}
while its center of energy stays at the origin
[Fig.~\ref{fig:loop}(b)]. Consider the component
\begin{equation}
M'^{03}=t'p'_z-z'\En'
\label{eq:M03}
\end{equation}
of the angular-momentum tensor, where $\En'$ is the energy and $z'=0$
the position of the center of energy. By Eq.~\eqref{eq:dM0i} it grows
in time,
\begin{equation}
\frac{\dd M'^{03}}{\dd t'}=p'_z=-\gamma v\mu B .
\label{eq:dM03}
\end{equation}
The hidden momentum does not contribute to $J'_y=s'_y$, because the
particle stays at the origin. It appears only in $M'^{03}$.

\subsection{Lorentz transformation}
\label{sec:boost}

A boost along $x$ gives the laboratory component $J_y=M^{31}$,
\begin{equation}
J_y=\gamma\left(J'_y-v\,M'^{03}\right) .
\label{eq:boost}
\end{equation}
With $\dd t=\gamma\,\dd t'$ and Eqs.~\eqref{eq:spinrest} and
\eqref{eq:dM03},
\begin{align}
\frac{\dd J_y}{\dd t}
&= \frac{\dd s'_y}{\dd t'} - v\,\frac{\dd M'^{03}}{\dd t'}
 = -\gamma\mu B + \gamma v^2\mu B
\nonumber\\
&= -\frac{\mu B}{\gamma} .
\label{eq:rate}
\end{align}
The hidden-momentum term leaves a fraction $1-v^2$ of the spin
contribution. Holding $M'^{03}$ constant, as for a free particle,
would instead give
\begin{equation}
\frac{\dd J_y}{\dd t}\Big|_{M'^{03}={\rm const}} = -\gamma\,\mu B .
\label{eq:naive}
\end{equation}
This exceeds the rate~\eqref{eq:rate} by $\gamma^2$.

\subsection{Laboratory frame}
\label{sec:lab}

In the laboratory, the cancellation occurs between spin and orbital
angular-momentum. The boost enlarges the transverse spin component,
$S_y=\gamma s'_y$. This component  changes at the rate
$\dd S_y/\dd t=\dd s'_y/\dd t'=-\gamma\mu B$.\footnote{The split of
$\vJ$ into spin and orbital parts depends on the reference point of
the spin. We take the point at rest in the rest frame of the particle.
The total $J_y$ does not depend on this choice.} The hidden momentum
is transverse to the boost and keeps its value,
$p_z=p'_z=-\gamma v\mu B$. In the laboratory, however, it moves along
the trajectory $x=vt$. Its angular-momentum $L_y=zp_x-xp_z$ about the
fixed origin  grows,
\begin{equation}
\frac{\dd L_y}{\dd t}=-v\,p_z=\gamma v^2\mu B ,
\label{eq:Lh}
\end{equation}
i.e., $\dd\bm L_{\rm h}/\dd t=\vv\times\vp_{\rm h}$, as in the
resolution of Mansuripur's paradox~\cite{Griffiths:2013}. The two
rates add up to Eq.~\eqref{eq:rate}.\footnote{The field of the dipole
does not change this. In the laboratory its electric field is
$\vE_{\rm d}=-\gamma\vv\times\vB'_{\rm d}$, with $\vB'_{\rm d}$ the
rest-frame field. For $\vmu\parallel\vv$ it is odd in the coordinate
along $\vv$ measured from the particle. The momentum
$\int\vE_{\rm d}\times\vB\,\dd^3x$ and the angular-momentum of this
interaction field vanish in a uniform $\vB$.}

The current loop gives a second way to find the torque. Let its
rest-frame area and current be $A'$ and $I'$, with $\mu=I'A'$ and
its normal along $\vv$ [Fig.~\ref{fig:loop}(a)]. Its area is
unchanged by the boost. Time dilation reduces the current to
$I=I'/\gamma$, giving the laboratory moment
\begin{equation}
\mu_{\rm lab}=IA'=\frac{\mu}{\gamma} .
\label{eq:mulab}
\end{equation}
The torque in the laboratory field is therefore
\begin{equation}
\frac{\dd\vJ}{\dd t}=\mu_{\rm lab}\,\hat{\bm x}\times\vB
 = -\frac{\mu B}{\gamma}\,\hat{\bm y} ,
\label{eq:looptorque}
\end{equation}
in agreement with Eq.~\eqref{eq:rate}. The factor $1/\gamma$ here
follows from time dilation of the current.

\subsection{Transverse moment}
\label{sec:transverse}

For comparison, let the moment be transverse, $\vmu=\mu\hat{\bm y}$, in
the same field. The torque $\vmu\times\vB'=\gamma\mu B\,\hat{\bm x}$
now points along $\vv$. The hidden momentum vanishes, since
$\vE'\parallel\vmu$. The component $J_x$ along the boost is not
changed by the boost, so with $\dd t=\gamma\,\dd t'$
\begin{equation}
\frac{\dd J_x}{\dd t}=\frac{1}{\gamma}\,\gamma\mu B=\mu B .
\label{eq:transverse}
\end{equation}
Time dilation compensates the stronger field.
In the loop picture, the laboratory current in the sides parallel to $\vv$ increases by $\gamma$, while their lengths decrease by the same factor. Their magnetic forces and their separation are therefore unchanged, giving the torque $\mu B$.

For any orientation of $\vmu$ in a field transverse to $\vv$, the
two cases give ($\parallel$ and $\perp$ refer to $\vv$)
\begin{equation}
\frac{\dd\vJ}{\dd t}=\vmu_{\rm lab}\times\vB, \qquad
\vmu_{\rm lab}=\vmu_\perp+\frac{\vmu_\parallel}{\gamma} .
\label{eq:general}
\end{equation}
This agrees with the moving-dipole torque derived
in Ref.~\cite{Griffiths2014Torque}.
 The longitudinal
moment gives transverse hidden momentum,
$\vmu_\parallel\times\vE'$. The contribution
$\vmu_\perp\times\vE'$ is along $\vv$ and carries no orbital
angular-momentum about the chosen origin.

\subsection{Precession frequency}
\label{sec:bmt}

Equation~\eqref{eq:rate} gives the rate of change of total angular-momentum about a fixed point. To describe polarization precession,
we follow the rest-frame vector $\vs'$ as a function of laboratory
time. For a neutral spin-$1/2$ particle, the
Bargmann--Michel--Telegdi (BMT) equation~\cite{Bargmann:1959gz} gives
$\dd\vs'/\dd t'=2\mu\,\vs'\times\vB'$. In a transverse laboratory
field, $B'=\gamma B$ and $\dd t=\gamma\,\dd t'$, so the laboratory
frequency is
\begin{equation}
\omega_{\rm lab} = 2\mu B ,
\label{eq:omega}
\end{equation}
independent of $\gamma$. This is the uniform rotation frequency of
the rest-frame polarization vector $\vs'$, expressed in laboratory
time. The direction of $\vmu_{\rm lab}$ rotates nonuniformly because
the boost scales its longitudinal and transverse components
differently.
For an ultrarelativistic Dirac neutrino,
this gives the  helicity-flip probability
$\sin^2(\mu_\nu BL)$ over a path of length $L$ through the
field~\cite{Giunti:2014ixa}.

\section{Dirac equation with a Pauli term}
\label{sec:dirac}

For a neutral fermion of mass $m$ and magnetic moment $\mu$ in a
uniform magnetic field $\vB$, the Dirac--Pauli Hamiltonian is
\begin{equation}
H = \bm\alpha\cdot\vp + \beta m - \mu\beta\,\bm\Sigma\cdot\vB .
\label{eq:DPH}
\end{equation}
By rotational invariance, the total angular-momentum
$\vJ=\bm x\times\vp+\bm\Sigma/2$ commutes with the free part.
With $[\Sigma_i,\Sigma_j]=2i\varepsilon_{ijk}\Sigma_k$, the Heisenberg
equation gives the operator relation
\begin{equation}
\frac{\dd\vJ}{\dd t} = i[H,\vJ] = \mu\beta\,\bm\Sigma\times\vB .
\label{eq:torqueop}
\end{equation}
For $\vB=B\hat{\bm z}$ this is $\dd J_y/\dd t=-\mu B\,\beta\Sigma_x$.

To obtain the torque to first order in $B$, we evaluate this operator
in a normalized free positive-energy state of momentum $\vp$. In the
Dirac representation,
$\beta\bm\Sigma=\operatorname{diag}(\bm\sigma,-\bm\sigma)$ and
\begin{equation}
u(\vp) = \sqrt{\frac{E+m}{2E}}
\begin{pmatrix}
\chi \\[4pt]
\dfrac{\bm\sigma\cdot\vp}{E+m}\,\chi
\end{pmatrix} ,
\label{eq:spinmat}
\end{equation}
where $E=\sqrt{p^2+m^2}$ and $\chi^\dagger\chi=1$. The Pauli
spinor $\chi$ describes the spin in the rest frame. Using
\begin{equation}
(\bm\sigma\cdot\vp)\,\bm\sigma\,(\bm\sigma\cdot\vp)
=p^2(\bm\sigma_\parallel-\bm\sigma_\perp)
\label{eq:pauliidentity}
\end{equation}
in $u^\dagger\beta\bm\Sigma u$ gives
\begin{equation}
\langle\beta\bm\Sigma\rangle = \langle\bm\sigma_\perp\rangle
+ \frac{m}{E}\,\langle\bm\sigma_\parallel\rangle ,
\label{eq:betaSigma}
\end{equation}
where $\parallel$ and $\perp$ refer to $\vp$. For $\vp$ and the spin
along $x$ and $\vB$ along $z$, Eqs.~\eqref{eq:torqueop} and
\eqref{eq:betaSigma} give $\dd\langle J_y\rangle/\dd t=-\mu B/\gamma$,
which is Eq.~\eqref{eq:rate}. For the spin along $y$ they give
Eq.~\eqref{eq:transverse}.

\section{Hidden momentum and chirality}
\label{sec:chirality}

With $\vmu=\mu\langle\bm\sigma\rangle$ and $m/E=1/\gamma$,
Eq.~\eqref{eq:betaSigma} gives the laboratory moment of the classical
loop, Eq.~\eqref{eq:general}. The two descriptions agree for both
orientations (Table~\ref{tab:corr}). The classical calculation
accounts for the longitudinal suppression through hidden momentum,
or through time dilation of the loop current in the laboratory.
The Dirac calculation relates it to chirality.

The matrix $\beta$ anticommutes with $\gamma_5$, while $\bm\Sigma$
commutes with it. The moment operator $\beta\bm\Sigma$ therefore
flips chirality. Its longitudinal component preserves helicity, and
its transverse components connect opposite helicities. 
Here ``preserves'' and ``connects'' refer to matrix elements between helicity states at the same momentum. A longitudinally polarized particle can still undergo a helicity transition in a transverse field, whose interaction Hamiltonian contains a transverse moment operator.

A relativistic helicity state has an opposite-chirality amplitude of
order $m/E$. A chirality flip at fixed helicity therefore gives the
suppression in Eq.~\eqref{eq:betaSigma}. The transverse operator flips
both chirality and helicity and needs no such factor.

The longitudinal component suppressed by this chirality argument is also the component whose hidden momentum contributes to the laboratory torque.
The correspondence holds for any neutral spin-$1/2$ particle
with a Pauli moment, including the neutron.

\begin{table}[t]
\caption{\label{tab:corr}Classical and Dirac--Pauli descriptions of a
neutral dipole moving through a transverse magnetic field. The moment
is perpendicular to $\vB$ in both columns. Torque and momentum
entries are magnitudes.}
\begin{ruledtabular}
\begin{tabular}{lcc}
 & $\vmu\parallel\vv$ & $\vmu\perp\vv$\\
\hline
rest-frame torque & $\gamma\mu B$ & $\gamma\mu B$\\
transverse $p'_{\rm h}$ & $\gamma v\mu B$ & 0\\
loop moment $\mu_{\rm lab}$ & $\mu/\gamma$ & $\mu$\\
laboratory torque & $\mu B/\gamma$ & $\mu B$\\
Pauli operator & $\beta\Sigma_\parallel$ & $\beta\bm\Sigma_\perp$\\
flips chirality & yes & yes\\
flips helicity & no & yes\\
$\langle\beta\bm\Sigma\rangle$ & $(m/E)\langle\sigma_\parallel\rangle$
 & $\langle\bm\sigma_\perp\rangle$\\
\end{tabular}
\end{ruledtabular}
\end{table}

\subsection{A light Dirac neutrino}
\label{sec:decoupling}

A Dirac neutrino illustrates the mass dependence of the torque. In
the minimal extension of the Standard Model with Dirac neutrino
masses, its magnetic moment is~\cite{Giunti:2014ixa}:
\begin{equation}
\mu_\nu=\frac{3eG_Fm_\nu}{8\sqrt2\,\pi^2} .
\label{eq:munu}
\end{equation}
For a neutrino of energy $E_\nu$ and Lorentz factor
$\gamma_\nu=E_\nu/m_\nu$, with its moment initially along its
velocity, a transverse magnetic field gives the torque magnitude
\begin{equation}
\tau_\nu=\frac{\mu_\nu B}{\gamma_\nu}
=\frac{3eG_FB}{8\sqrt2\,\pi^2}\frac{m_\nu^2}{E_\nu} .
\label{eq:nutorque}
\end{equation}
One power of the mass comes from the magnetic moment; the other from
the longitudinal matrix element in Eq.~\eqref{eq:betaSigma}. Hidden
momentum accounts for this second factor in the classical
description. At fixed $E_\nu$ and $B$, the torque vanishes
quadratically as $m_\nu\to0$. The rotation frequency of the rest-frame
polarization in laboratory time, $\omega_\nu=2\mu_\nu B$, vanishes
linearly. 

This example also applies to the proposal of Carneiro and Sobrinho
that neutrino spin precession modifies the muon anomaly inferred
from the positron time spectrum~\cite{Carneiro:2023avy}. Their
predicted difference between J-PARC and Fermilab comes from the
different decay kinematics at the two muon beam
energies~\cite{Carneiro:2026kuz}. The estimate uses the neutrino
angular-momentum rate $\gamma_\nu\mu_\nu B$. Including hidden
momentum gives $\mu_\nu B/\gamma_\nu$ and removes its Lorentz
enhancement. The polarization-precession frequency in laboratory
time likewise has no such enhancement, Eq.~\eqref{eq:omega}. We
therefore expect no measurable difference between J-PARC and
Fermilab from neutrino magnetic moments in this model.

\section{Conclusions}
\label{sec:conclusions}

Hidden momentum makes the time-space components of a dipole's
angular-momentum tensor change even while its center of energy is at
rest. Including these components in a boost gives the laboratory
moment $\vmu_\perp+\vmu_\parallel/\gamma$ for motion through a
transverse magnetic field. The Dirac--Pauli equation gives the same
torque. Its longitudinal suppression follows from a chirality flip
at fixed helicity, with hidden momentum providing the classical
counterpart.

In the Dirac-neutrino example, the torque for a moment along the
velocity vanishes quadratically with the mass at fixed energy. One
power of the mass comes from the moment and the other from the
longitudinal suppression. This mass limit illustrates the
correspondence between the classical and quantum descriptions.

\begin{acknowledgments}
This research was funded by the Natural Sciences and Engineering
Research Council of Canada (NSERC).
\end{acknowledgments}

\section*{AI use disclosure}
The role of the hidden momentum in the neutrino problem was first
noticed, and parts of the analysis and of the text were prepared, with
the help of Anthropic's Claude (models Opus~5.5, Fable~5.1, and
Fable~5.2), which also wrote the TikZ code of Fig.~\ref{fig:loop}.
OpenAI's ChatGPT-6 Pro  supplied scientific explanations and consistency checks, and assisted with editing the prose. The
authors directed this work, checked all derivations, numbers, and cited
sources, and revised the text; they take full responsibility for the
content of this paper.

\bibliographystyle{andrzej}
\bibliography{refs}

\end{document}